\documentclass[printer]{biometrika}

\usepackage{amsmath,mathtools,etoolbox}
\usepackage[T1]{fontenc}
\usepackage{txfonts}
\usepackage{booktabs,array,longtable,calc,needspace,float,placeins,pdflscape}
\usepackage{enumitem}
\usepackage{xr-hyper}
\usepackage[hidelinks,pdfencoding=auto]{hyperref}
\usepackage{bookmark}
\makeatletter
\renewcommand{\arabic}[1]{\expandafter\@arabic\csname c@#1\endcsname}

\counterwithin{proposition}{section}
\counterwithin{assumption}{section}
\@for\resultname:=theorem,lemma,corollary,remark\do{%
  \expandafter\let\csname c@\resultname\endcsname\c@proposition
  \expandafter\let\csname the\resultname\endcsname\theproposition}
\@for\resultname:=proposition,theorem,lemma,corollary,remark,assumption\do{%
  \expandafter\edef\csname theH\resultname\endcsname{%
    \noexpand\theHsection.\noexpand\arabic{\resultname}}}
\AtBeginEnvironment{figure}{\figwidth=\linewidth}
\patchcmd{\ps@plain}{\break\@copyrightinfo}{}{}{}
\def\ps@submissionfirst{\ps@plain\let\@oddfoot\@empty\let\@evenfoot\@empty}

\makeatother
\newcommand{\runinheading}[1]{\par\addvspace{.55\baselineskip}%
  \noindent\textup{#1}\enspace\ignorespaces}

\newcommand{\HS}{\mathrm{HS}}
\newcommand{\op}{\mathrm{op}}
\newcommand{\F}{\mathrm{F}}
\newcommand{\pair}{\mathrm{pair}}
\newcommand{\indep}{\mathrel{\perp\!\!\!\perp}}
\DeclareMathOperator{\diag}{diag}

\DeclareMathOperator*{\argmin}{arg\,min}

\hypersetup{pdftitle={Functional exponential-family graphical models: estimation, structure recovery, and minimax optimality},pdfauthor={Gefei Li, Yibo Yan and Riquan Zhang}}
\makeatletter
\expandafter\gdef\csname r@app:notation\endcsname{{S18}{64}{}{section.0.18}{FEGM_R25_Supplement.pdf}}%
\expandafter\gdef\csname r@app:proofs\endcsname{{S1}{3}{}{section.0.1}{FEGM_R25_Supplement.pdf}}%
\expandafter\gdef\csname r@app:solver-details\endcsname{{S10}{44}{}{section.0.10}{FEGM_R25_Supplement.pdf}}%
\expandafter\gdef\csname r@cor:projection-components\endcsname{{S3.1}{5}{}{corollary.0.3.1}{FEGM_R25_Supplement.pdf}}%
\expandafter\gdef\csname r@fig:eeg-representation\endcsname{{S3}{59}{}{figure.0.3}{FEGM_R25_Supplement.pdf}}%
\expandafter\gdef\csname r@fig:projection-control\endcsname{{S1}{49}{}{figure.0.1}{FEGM_R25_Supplement.pdf}}%
\expandafter\gdef\csname r@fig:s5-roc-pr\endcsname{{S2}{56}{}{figure.0.2}{FEGM_R25_Supplement.pdf}}%
\expandafter\gdef\csname r@fp:cor:boundedpenalty\endcsname{{S5.1}{13}{}{corollary.0.5.1}{FEGM_R25_Supplement.pdf}}%
\expandafter\gdef\csname r@fp:lem:fullcurv\endcsname{{S4.5}{8}{}{lemma.0.4.5}{FEGM_R25_Supplement.pdf}}%
\expandafter\gdef\csname r@fp:lem:schurtail\endcsname{{S4.6}{9}{}{lemma.0.4.6}{FEGM_R25_Supplement.pdf}}%
\expandafter\gdef\csname r@fp:prop:bias\endcsname{{S4.7}{10}{}{proposition.0.4.7}{FEGM_R25_Supplement.pdf}}%
\expandafter\gdef\csname r@fp:prop:interactioncurv\endcsname{{S4.2}{7}{}{proposition.0.4.2}{FEGM_R25_Supplement.pdf}}%
\expandafter\gdef\csname r@lem:expected-risk\endcsname{{S9.1}{31}{}{lemma.0.9.1}{FEGM_R25_Supplement.pdf}}%
\expandafter\gdef\csname r@prop:r8-core\endcsname{{S4.8}{10}{}{proposition.0.4.8}{FEGM_R25_Supplement.pdf}}%
\expandafter\gdef\csname r@prop:uniform-packing\endcsname{{S9.4}{36}{}{proposition.0.9.4}{FEGM_R25_Supplement.pdf}}%
\expandafter\gdef\csname r@sec:minimax-proof\endcsname{{S9}{31}{}{section.0.9}{FEGM_R25_Supplement.pdf}}%
\expandafter\gdef\csname r@sec:real-data-design\endcsname{{S15}{58}{}{section.0.15}{FEGM_R25_Supplement.pdf}}%
\expandafter\gdef\csname r@sec:simulation-additional-panels\endcsname{{S11.2}{50}{}{subsection.0.11.2}{FEGM_R25_Supplement.pdf}}%
\expandafter\gdef\csname r@sg:prop:support\endcsname{{S7.8}{27}{}{proposition.0.7.8}{FEGM_R25_Supplement.pdf}}%
\expandafter\gdef\csname r@supp:dev\endcsname{{S14}{58}{}{section.0.14}{FEGM_R25_Supplement.pdf}}%
\expandafter\gdef\csname r@supp:formal-outcomes\endcsname{{S13.1}{53}{}{subsection.0.13.1}{FEGM_R25_Supplement.pdf}}%
\expandafter\gdef\csname r@supp:node-curvature\endcsname{{S7.2}{17}{}{subsection.0.7.2}{FEGM_R25_Supplement.pdf}}%
\expandafter\gdef\csname r@supp:paired-projection\endcsname{{S11.1}{49}{}{subsection.0.11.1}{FEGM_R25_Supplement.pdf}}%
\expandafter\gdef\csname r@supp:path-triangle\endcsname{{S3.2}{5}{}{subsection.0.3.2}{FEGM_R25_Supplement.pdf}}%
\expandafter\gdef\csname r@supp:physionet-held-out\endcsname{{S17}{63}{}{section.0.17}{FEGM_R25_Supplement.pdf}}%
\expandafter\gdef\csname r@supp:quantitative-details\endcsname{{S7.11}{29}{}{subsection.0.7.11}{FEGM_R25_Supplement.pdf}}%
\expandafter\gdef\csname r@supp:r5-eeg-model\endcsname{{S15.2}{59}{}{subsection.0.15.2}{FEGM_R25_Supplement.pdf}}%
\expandafter\gdef\csname r@supp:r5-reg\endcsname{{S7.1}{17}{}{subsection.0.7.1}{FEGM_R25_Supplement.pdf}}%
\expandafter\gdef\csname r@supp:revision-diagnostics\endcsname{{S11}{49}{}{section.0.11}{FEGM_R25_Supplement.pdf}}%
\expandafter\gdef\csname r@supp:simulation-details\endcsname{{S12}{51}{}{section.0.12}{FEGM_R25_Supplement.pdf}}%
\expandafter\gdef\csname r@tab:fegm-motor-imagery-prediction\endcsname{{S15}{63}{}{table.0.15}{FEGM_R25_Supplement.pdf}}%
\expandafter\gdef\csname r@tab:paired-projection\endcsname{{S1}{50}{}{table.0.1}{FEGM_R25_Supplement.pdf}}%
\expandafter\gdef\csname r@tab:r12-core-graph\endcsname{{S7}{54}{}{table.0.7}{FEGM_R25_Supplement.pdf}}%
\expandafter\gdef\csname r@tab:rounding\endcsname{{S10}{56}{}{table.0.10}{FEGM_R25_Supplement.pdf}}%
\expandafter\gdef\csname r@tab:s5-extra-selection\endcsname{{S8}{55}{}{table.0.8}{FEGM_R25_Supplement.pdf}}%
\expandafter\gdef\csname r@tab:s5-extra-sizes\endcsname{{S9}{55}{}{table.0.9}{FEGM_R25_Supplement.pdf}}%
\expandafter\gdef\csname r@tab:uci-ridge-118\endcsname{{S14}{63}{}{table.0.14}{FEGM_R25_Supplement.pdf}}%
\makeatother

\providecommand{\sFiveAlt}[1]{%
\par\smallskip\noindent\begin{minipage}{\linewidth}%
\footnotesize Alt text: #1\end{minipage}}
\begin{document}
\lefthyphenmin=2 \righthyphenmin=3
\hyphenation{full lemma Lemma}
\jname{Biometrika}\endpage{\getrefbykeydefault{r5:last-main}{page}{1}}
\jyear{}\jvol{}\jnum{}\cyear{}\copyrightinfo{}
\markboth{G.~Li \etal}{Functional exponential-family graphical models}
\title{Functional exponential-family graphical models: Estimation, structure recovery, and minimax optimality}
\author{Gefei Li, Yibo Yan \and Riquan Zhang}
\affil{School of Statistics and Data Science, Shanghai University of International Business and Economics, 1900 Wenxiang Road, Songjiang, Shanghai 201620, China
  \email{gefeili197@gmail.com}\email{ybyan@suibe.edu.cn}\email{rqzhang@suibe.edu.cn}}
\maketitle
\thispagestyle{submissionfirst}

\begin{abstract}
Modelling conditional dependence among non-Gaussian random curves remains a challenging problem in functional data analysis. To address this problem, we introduce a functional exponential-family graphical model with a known product Gaussian reference measure that accommodates non-Gaussian random curves and infinite-dimensional interactions. The model is identifiable, and its conditional independence structure is characterized by the vanishing of pairwise interaction operators. Exact marginalization reveals how functional truncation can alter the graph and yields a quadratic bound on projection ambiguity for a fixed number of nodes. A group-penalized score matching estimator is developed without evaluating the normalizing constant. Finite-sample error bounds and sufficient conditions for exact graph recovery are established. Under suitable regularity conditions, the estimator attains the full-curve minimax rates for interaction operator estimation under squared Hilbert–Schmidt loss using finitely many coordinates per curve. For growing graphs, the minimax rate captures the distinct costs of operator estimation and locating active pairs. Simulations demonstrate competitive edge ranking, and two electroencephalography studies show that non-Gaussian score matching improves conditional density prediction over its Gaussian counterpart for most held-out participants.

\end{abstract}

\section{Introduction}\label{sec-intro}


A functional graphical model represents each vertex by a random curve and uses conditional independence to describe dependence among curves. In a longitudinal gene-expression study, each node can represent one gene's expression trajectory. An edge joins two genes whose trajectories are conditionally dependent given the trajectories of the remaining genes. For Gaussian curves, the covariance structure determines the graph, although an infinite-rank covariance operator has no bounded inverse. For non-Gaussian curves, this inverse-covariance representation is generally unavailable.

Existing functional graphical models follow several directions. Gaussian approaches include precision estimation from truncated principal component scores \citep{QiaoGuoJames2019}, partial separability \citep{ZapataOhPetersen2022}, function-on-function neighbourhood selection \citep{ZhaoEtAl2024} and regularized inverse-correlation operators on the full function space \citep{WaghmareMasakPanaretos2025}. For sparsely or densely sampled curves, \citet{QiaoQianJamesGuo2020} allow conditional dependence to vary over the curve domain. Non-Gaussian alternatives use kernels for additive conditional independence \citep{LiSolea2018}, Gaussian copulas \citep{SoleaLi2022}, additive score models \citep{SoleaDette2022} or nonlinear sufficient dimension reduction \citep{KimLi2026}. These approaches leave room for a joint model that accommodates non-Gaussian curves and assigns an explicit interaction operator to each pair.

To address this gap, we develop a functional exponential-family graphical model. Its log density relative to a known product Gaussian measure combines bounded node potentials on a fixed finite-dimensional core with bilinear interactions between entire curves. The node potentials allow departures from Gaussianity. Each interaction is represented by a Hilbert--Schmidt operator that may have infinite rank and couple different frequencies. Under the model assumptions, two curves are conditionally independent given the others if and only if their interaction operator vanishes. The construction extends the node functions and pairwise interactions of \citet{YangNingLiu2018} to functional observations.

A central difficulty is that projecting curves onto finitely many coordinates can change their conditional independence graph. The law of the retained coordinates is obtained by integrating out the omitted ones. When the core, that will be specified in Section~\ref{sec:2.1} is retained, this integration adds a Schur-complement correction to the truncated quadratic term. A coordinate omitted from one curve can thus induce an interaction between two of its neighbours. For example, a path and a triangle can have identical projected laws. Even with arbitrarily many observations at a fixed resolution, the population fit can therefore differ from the direct truncation. A second difficulty arises in reconstructing the original operators, since small reference eigenvalues amplify errors in the standardized coefficients.

We estimate the model by finite-dimensional score matching \citep{Hyvarinen2005,Lin2016}. Differentiating the working log density with respect to the retained coordinates eliminates the normalizing constant. In likelihood-based analyses of fully and partially observed exponential-family graphs, \citet{ChenBhadraChakraborty2026} handle this constant by importance sampling. The score matching loss is quadratic in the parameters. A group penalty is applied to the interaction blocks, while the node coefficients are estimated jointly without penalization. The constrained convex problem is solved by the consensus alternating direction method of multipliers (ADMM). To separate projection error from estimation error, we distinguish the direct truncation, the unpenalized population fit and the penalized sample estimator.

Our contributions are fourfold. First, we introduce a functional exponential-family graphical model that accommodates non-Gaussian random curves and infinite-dimensional interactions. The existence and identifiability of the model are established, and its conditional independence structure is characterized by the vanishing of the interaction operators. The exact marginal law of the retained coordinates is further derived, revealing how omitted interactions can induce additional dependencies. The resulting projection ambiguity is quantified through an \(O(t^2)\) bound on the discrepancy between the direct retained interaction operators of models with identical retained laws and omitted interaction norms bounded by \(t\).

Second, a group-penalized score matching estimator is developed for the proposed model, allowing the node coefficients and interaction operators to be jointly estimated without evaluating the normalizing constant. Finite-sample error bounds are established for both sets of parameters, explicitly accounting for functional truncation and sampling variability. For a fixed number of nodes, a separate likelihood-based estimator is shown to achieve the parametric rate for the node coefficients. For growing graphs, uniform nodewise consistency is established, together with sufficient conditions for exact graph recovery.

Third, the minimax optimality of the proposed group-penalized score matching estimator is established for interaction operator estimation under squared Hilbert--Schmidt loss. Matching upper and lower bounds are derived for both fixed and growing numbers of nodes over appropriate smoothness and sparsity classes. In particular, the full-curve minimax rate is shown to be attainable using only finitely many coordinates per curve. For growing graphs, the resulting minimax rate captures the distinct statistical costs of estimating an operator on a given pair and identifying the active pairs.

Finally, simulation studies are conducted to investigate the effects of functional truncation on graph recovery and to compare the proposed method with competing approaches in density estimation, operator reconstruction, edge ranking and graph selection. The results demonstrate competitive performance of the proposed estimator in operator reconstruction and edge ranking under both Gaussian and non-Gaussian settings, while illustrating how projection can induce spurious edges or conceal genuine ones. Two electroencephalography (EEG) studies, based on UCI single-stimulus and PhysioNet motor-imagery recordings, provide further assessments of conditional density estimation and prediction using graph neighbourhoods in held-out participants.

The remainder of the paper is organized as follows. Section~\ref{sec:model} introduces the model and its graphical interpretation. Section~\ref{sec:estimation} describes estimation and tuning, and Section~\ref{sec:theory} gives the theoretical results. Sections~\ref{sec:simulation-design} and~\ref{sec:eeg-analysis} report the simulations and EEG analyses, respectively. Section~\ref{sec-conc} concludes the paper and outlines directions for future research.

\section{Functional exponential-family graphical model}\label{sec:model}
In this section, we introduce the functional exponential-family graphical model, establish its existence and identifiability, and characterize the conditional independence structure through the interaction operators.
\subsection{The graph and its joint law}\label{sec:2.1}

The model assigns an interaction operator to each pair of curves in $X=(X_1,\ldots,X_p)$, where $X_j\in\mathcal H_j=L^2[0,1]$. In the undirected graph $G=(V,E)$ with $V=\{1,\ldots,p\}$, a pair $(j,k)$ is absent from $E$ when $X_j$ and $X_k$ are conditionally independent given the other $p-2$ curves, denoted by $X_{-(j,k)}$. Dependence is specified through a pairwise exponential-family density with respect to a product reference measure $\mu$ on $\mathcal H=\bigoplus_j\mathcal H_j$,
\begin{equation}
 \frac{\mathrm d\mathbb P_{\theta}}{\mathrm d\mu}(x)
 =\exp\bigg\{\sum_{j=1}^p f_j(x_j)+\sum_{j<k}h_{jk}(x_j,x_k)-\Psi(\theta)\bigg\}.
 \label{eq:joint}
\end{equation}
Here $f_j$ acts on a single curve, $h_{jk}$ couples two curves, and $\Psi(\theta)$ is the log normalizing constant. For scalar nodes, \citet{YangRavikumarAllenLiu2015} construct joint laws from exponential-family conditionals, and \citet{YangNingLiu2018} allow unspecified node base measures. For curves, a Gaussian reference law provides coordinates for specifying both potentials.

Take $\mu=\bigotimes_{j=1}^{p}N_{\mathcal H_j}(0,\mathcal C_j)$,
where $\mathcal C_j$ are known positive, injective, trace-class
covariance operators, and write
$\mathcal C=\operatorname{diag}(\mathcal C_1,\ldots,\mathcal C_p)$.
The product structure ensures that dependence between curves
arises exclusively from the pairwise interaction terms in \eqref{eq:joint}.
Let $(\lambda_{jr},\phi_{jr})_{r\geq 1}$ be the eigenpairs of
$\mathcal C_j$, with eigenvalues arranged in nonincreasing order
and eigenfunctions forming a fixed orthonormal basis of
$\mathcal H_j$. Define the standardized coordinates
$z_{jr}(x_j)=\langle x_j,\phi_{jr}\rangle/\lambda_{jr}^{1/2}$
and the coordinate map
$\mathcal Q_j x_j=\{z_{jr}(x_j)\}_{r=1}^{r_0}$,
where $r_0$ is fixed. We call these coordinates the core of node $j$.

Let $T_j:\mathbb R^{r_0}\to\mathbb R^{q_0}$ be a known
node-specific sufficient statistic map. The node and pairwise interaction potentials are
\begin{align}
    f_j(x_j)
    &=g_j(\mathcal Q_jx_j;\eta_j),\qquad
    g_j(u;\eta_j)=\eta_j^\top T_j(u),\label{eq:node}\\
    h_{jk}(x_j,x_k)
    &=\langle x_j,\mathcal K_{jk}x_k\rangle
    =\int_0^1\!\int_0^1
    x_j(t)\kappa_{jk}(t,v)x_k(v)\,\mathrm{d}v\,\mathrm{d}t.
    \label{eq:kernel}
\end{align}
Here $\eta_j\in\mathbb R^{q_0}$ is the node-specific natural
parameter vector associated with $T_j$, and
$\mathcal K_{jk}:\mathcal H_k\to\mathcal H_j$ is a
Hilbert--Schmidt interaction operator with kernel
$\kappa_{jk}\in L^2([0,1]^2)$.
Set $\mathcal K_{kj}=\mathcal K_{jk}^{*}$ and
$\mathcal K_{jj}=0$.

Equations \eqref{eq:joint}--\eqref{eq:kernel} define the functional exponential-family
graphical model, parameterized by
$\theta=(\eta,\mathcal K)$, where
$\eta=(\eta_1^\top,\ldots,\eta_p^\top)^\top$
collects the node coefficients and
$\mathcal K=(\mathcal K_{jk})_{j,k=1}^{p}$
is the self-adjoint block operator on $\mathcal H$.
While the node potentials depend only on the first $r_0$
coordinates, the interaction operators may couple arbitrary
coordinates of two curves.
The Gaussian reference and the finite-dimensional structure
of the node potentials permit exact marginalization over
omitted coordinates whenever the retained coordinates
contain the entire core.

To see how an interaction enters both node conditionals, let $m_j(x_{-j})=\sum_{k\ne j}\mathcal K_{jk}x_k$. The conditional law at that node has density
\[
 \frac{\mathrm d\mathbb P_\theta(\,\cdot\mid x_{-j})}{\mathrm d\mu_j}(x_j)
 \ \propto\ \exp\{g_j(\mathcal Q_j x_j;\eta_j)+\langle x_j,m_j(x_{-j})\rangle\},
 \qquad \mu_j=N_{\mathcal H_j}(0,\mathcal C_j).
\]
A change in $x_k$ shifts the linear term at $j$ through $\mathcal K_{jk}$. The adjoint governs the reverse conditional, and $g_j$ determines the departure from a Gaussian shift. 

\subsection{Identifiability and conditional independence}

The next two assumptions ensure that the joint law exists, identifies $\mathcal K_{jk}$ and admits a graph characterized by the vanishing of these operators.

\begin{assumption}[Node potentials]\label{ass:node}
Each coefficient domain $\mathcal E_j\subset\mathbb R^{q_0}$ is compact, convex and contains zero. Each $T_j$ is twice continuously differentiable. Uniformly in $j$, $u\in\mathbb R^{r_0}$ and $\eta_j\in\mathcal E_j$, the potential, its gradient and its Hessian have bounds
\begin{equation}
 |g_j(u;\eta_j)|\le G_0,\qquad \|\nabla g_j(u;\eta_j)\|_2\le G_1,\qquad
 \|\nabla^2 g_j(u;\eta_j)\|_{\op}\le a.\label{eq:bounds}
\end{equation}
The exponential-family representation is minimal, that is,
for any $v\in\mathbb R^{q_0}$ and $c\in\mathbb R$,
\begin{equation}
 v^\top T_j(u)=c\ \text{for all }u\in\mathbb R^{r_0}\quad\Longrightarrow\quad v=0.\label{eq:minimal}
\end{equation}
\end{assumption}

\begin{assumption}[Stability]\label{ass:stability}
For $\mathcal B=\mathcal C^{1/2}\mathcal K\mathcal C^{1/2}$,
\begin{equation}
 \|\mathcal B\|_{\op}\le b,\qquad 1-a-b>0.\label{eq:stability}
\end{equation}
The constants are uniform along the model sequence, with $1-a-b$ bounded away from zero.
\end{assumption}

The minimality condition \eqref{eq:minimal} excludes changes in the coefficients that add a constant to the potential \citep{WainwrightJordan2008}. For computation and analysis, let $\mathcal V_j=\operatorname{span}(\mathcal E_j)$, $q_j=\dim\mathcal V_j$ and choose an isometry $\mathcal U_j:\mathbb R^{q_j}\to\mathcal V_j$ onto this span. In these coordinates,
\[
 \widetilde T_j=\mathcal U_j^*T_j,\qquad
 \eta_j^\circ=\mathcal U_j^*\eta_j,\qquad
 g_j(u;\eta_j)=(\eta_j^\circ)^\top\widetilde T_j(u).
\]
This change preserves Euclidean distances between admissible coefficients. Nodes with $q_j=0$ have no free node coefficient. Under Assumption~\ref{ass:stability}, the Gaussian precision $\mathcal I-\mathcal B$ has lower bound $1-b$. The node Hessians leave a curvature margin of at least $1-a-b$.

The next two results establish existence and identifiability of the law and characterize its graph by conditional factorization \citep{Besag1974}.

\begin{proposition}[Existence and identifiability]\label{prop:identification}
Under Assumptions~\ref{ass:node} and~\ref{ass:stability}, the normalizing integral in \eqref{eq:joint} is finite, and $\mathbb P_\theta$ is equivalent to $\mu$. For fixed reference and features, equality of two such laws implies equality of all their node coefficients and interaction operators.
\end{proposition}

\begin{proposition}[The graph of the curves]\label{prop:ci}
Under the same assumptions, for every $j<k$,
\begin{equation}
 X_j\indep X_k\mid X_{-(j,k)}\quad\Longleftrightarrow\quad \mathcal K_{jk}=0 .
 \label{eq:ci}
\end{equation}
Consequently, $E(\mathcal K)=\{(j,k):j<k,\ \|\mathcal K_{jk}\|_{\HS}>0\}$.
\end{proposition}

The Gaussian submodel admits two familiar
representations of the graph of the curves. Setting $\eta=0$ gives
\begin{equation}
  \mathbb P_{0,\mathcal K}
  = N_{\mathcal H}\bigl\{
      0,\mathcal C^{1/2}(\mathcal I-\mathcal B)^{-1}
      \mathcal C^{1/2}
    \bigr\}.
  \label{eq:gaussian}
\end{equation}
Suppose first that each interaction involves only the first $M$
reference coordinates of the two curves it couples. The omitted
coordinates are then independent of the retained ones and of one
another. Let $B$ be the matrix of $\mathcal B$ on the retained
coordinates. The standardized coordinate vector has precision matrix
$I_{pM}-B$. As in \citet{QiaoGuoJames2019}, two curves are adjacent
exactly when the corresponding off-diagonal precision block is nonzero.

Alternatively, suppose that the reference covariances share an
eigenbasis $\{\phi_r\}_{r\geq 1}$ and that every $\mathcal K_{jk}$ is
diagonal in this basis. The Gaussian vectors
$(\langle X_j,\phi_r\rangle)_{j=1}^p$ are then independent across $r$.
This gives the partially separable structure studied by
\citet{ZapataOhPetersen2022}. The edge set of the functional graph
is the union of the edge sets of these $p$-dimensional Gaussian graphs.

In the full model, interactions can couple distinct frequencies
throughout the spectrum, and node potentials can induce non-Gaussian
variation. The edge criterion in Proposition~\ref{prop:ci} continues
to hold. If $g_j\equiv 0$, the conditional law at node $j$ is Gaussian
even when the other node potentials are nonzero,
\[
  X_j\mid X_{-j}
  \sim N_{\mathcal H_j}\!\bigg(
    \mathcal C_j\sum_{k\ne j}\mathcal K_{jk}X_k,\,
    \mathcal C_j
  \bigg).
\]
More generally, conditioning on the first $r_0$ reference coordinates
of every curve fixes all the node potentials. The remaining coordinates
therefore have the same joint conditional law as under
\eqref{eq:gaussian} with the same interaction operators.

\section{Score matching for functional graphical models}\label{sec:estimation}
In this section, we develop a group-penalized score matching estimator for the node coefficients and interaction operators, and describe how the estimated interaction blocks are used to recover the graph.

\subsection{The working density and its population target}\label{subsec:method_score}
The first step is to specify a working density for the retained coordinates and identify its population target.

Let $X^{(1)},\ldots,X^{(n)}$ be independent replicates from the law in \eqref{eq:joint} with parameter $\theta_0=(\eta_0,\mathcal K_0)$, where $\eta_0=\{(\eta_1^0)^\top,\ldots,(\eta_p^0)^\top\}^\top$ and $\mathcal K_0=(\mathcal K_{jk}^0)_{j,k=1}^p$. Recall that $\mathcal C_j\phi_{jr}=\lambda_{jr}\phi_{jr}$, $r=1,2,\ldots$. At resolution $M\ge r_0$, retain the first $M$ standardized coordinates of each curve,
\begin{equation}
 Z_j^{(i)}=\biggl\{\frac{\langle X_j^{(i)},\phi_{jr}\rangle}{\lambda_{jr}^{1/2}}\biggr\}_{r=1}^{M},
 \qquad Z_i^{(M)}=\bigl[\{Z_1^{(i)}\}^\top,\ldots,\{Z_p^{(i)}\}^\top\bigr]^\top.\label{eq:sample-coefficients}
\end{equation}
Write $Z_i$ for $Z_i^{(M)}$ when the resolution is clear. Under the reference measure $\mu$,
$Z_i\sim N(0,I_{pM})$.
Let $p_0^{(M)}$ denote the Lebesgue density of $Z_i$
under the true law $\mathbb P_{\theta_0}$.
For $z=(z_1^\top,\ldots,z_p^\top)^\top\in\mathbb R^{pM}$,
write $z_j^{(r_0)}=(z_{j1},\ldots,z_{jr_0})^\top$
for the first $r_0$ coordinates of $z_j$.

Restricting the interaction operator $\mathcal K_{jk}$
to the first $M$ reference coordinates of each curve
yields the bilinear form $z_j^\top B_{jk}z_k$, where
\[
    [B_{jk}]_{r\ell}
    =(\lambda_{jr}\lambda_{k\ell})^{1/2}\,
    \langle\phi_{jr},\mathcal K_{jk}\phi_{k\ell}\rangle,
    \qquad 1\leq r,\ell\leq M.
\]
Since $M\geq r_0$, the node potentials are retained exactly.
Combining these potentials and the truncated interactions
with the standard Gaussian reference density gives
the working density
\begin{align}
    q_\vartheta^{(M)}(z)
    &\propto\exp\{-\|z\|_2^2/2+u_\vartheta(z)\},
    \qquad \vartheta=(\eta,B),\label{eq:working}\\
    u_\vartheta(z)
    &=\sum_{j=1}^p\eta_j^\top T_j\{z_j^{(r_0)}\}
    +\frac12z^\top Bz,\label{eq:workingenergy}
\end{align}
where $B=(B_{jk})_{j,k=1}^p$ with
$B_{jk}\in\mathbb R^{M\times M}$.
The restrictions in Assumptions~\ref{ass:node} and~\ref{ass:stability} give the parameter space
\begin{equation}
 \Theta_M=\{(\eta,B):\eta_j\in\mathcal E_j,\ B=B^\top,\ B_{jj}=0,\ \|B\|_{\op}\le b\}.\label{eq:feasible}
\end{equation}

Score matching \citep{Hyvarinen2005} eliminates the normalizing constant by differentiating the log density with respect to $z$. The resulting score is
\[
    s_\vartheta(z)
    =\nabla_z\log q_\vartheta^{(M)}(z)
    =-z+\nabla_z u_\vartheta(z).
\]
The resulting criterion measures the discrepancy between
$s_\vartheta$ and the score of the true marginal
density $p_0^{(M)}$. The Gaussian tails of $p_0^{(M)}$
and the bounded derivatives of the node potentials
justify integration by parts, yielding the following
loss and its empirical average up to terms independent of the fitted parameter,
\begin{align}
    \ell_M(\vartheta;z)
    &=\frac12\|\nabla_z u_\vartheta(z)\|_2^2
    +\Delta_z u_\vartheta(z)
    -z^\top\nabla_z u_\vartheta(z),
    \label{eq:smloss}\\
    L_{n,M}(\vartheta)
    &=\frac1n\sum_{i=1}^n\ell_M(\vartheta;Z_i).
    \label{eq:sampleloss}
\end{align}
Here $\Delta_z$ is the Laplacian with respect to $z$. Taking expectations under $p_0^{(M)}$ gives
\begin{equation}
    \mathbb E\{\ell_M(\vartheta;Z)\}
    =\frac12\mathbb E\Bigl\{
    \left\|s_\vartheta(Z)
    -\nabla_z\log p_0^{(M)}(Z)\right\|_2^2\Bigr\}
    +c_{0,M},
    \label{eq:populationloss}
\end{equation}
where $c_{0,M}$ is independent of $\vartheta$.
Since $u_\vartheta$ is linear in $\vartheta$,
the empirical loss $L_{n,M}(\vartheta)$ is a convex
quadratic function of $\vartheta$.

To distinguish the effect of functional truncation from the discrepancy induced by the working model, we consider two population parameters at each resolution $M$. The direct truncation retains the original node coefficients and restricts the interaction operators to the observed coordinates.
For a given $M$, let $K_{jk}^0$ denote the matrix
representation of $\mathcal K_{jk}^0$ with respect to
the first $M$ reference eigenfunctions of nodes $j$ and $k$,
and write
$\Lambda_{j,M}=\diag(\lambda_{j1},\ldots,\lambda_{jM})$.
The resulting truncated parameter is
\begin{equation}
    \vartheta_{0,M}=(\eta_0,B_{0,M}),\qquad
    B_{jk}^0=\Lambda_{j,M}^{1/2}K_{jk}^0
    \Lambda_{k,M}^{1/2},
    \label{eq:truncated-truth}
\end{equation}
where $B_{0,M}=(B_{jk}^0)_{j,k=1}^p$.

The second is the pseudo-true parameter, defined by
\begin{equation}
    \vartheta_M^*=(\eta_M^*,B_M^*)
    \in\argmin_{\vartheta\in\Theta_M}
    \mathbb E\{\ell_M(\vartheta;Z)\}.
    \label{eq:pseudotrue}
\end{equation}
By \eqref{eq:populationloss}, $\vartheta_M^*$ minimizes
the discrepancy between the score of the working density
and that of the true marginal density $p_0^{(M)}$.
In general, the direct truncation and the pseudo-true parameter need not coincide, and the difference between them is characterized in Section~\ref{subsec:theory-projection} in terms of the contribution of the omitted coordinates.

\subsection{The group-penalized score matching estimator}\label{subsec:method_sparse}

Graph selection is implemented by penalizing each $M\times M$ block $B_{jk}$ as a group. By Proposition~\ref{prop:ci}, an absent edge corresponds to a zero interaction operator. Recovery of the full graph from the retained blocks therefore also depends on how much of each interaction is omitted.
In functional Gaussian graphical models, \citet{QiaoGuoJames2019}
penalize the entries of precision-matrix blocks jointly
in a likelihood framework. For scalar-node graphical
models, penalized score matching has been developed for
parametric interactions \citep{Lin2016} and expansions
of pairwise potentials
\citep{Janofsky2018,SunKolarXu2015}.
Here a Frobenius penalty is added to the empirical score matching loss in \eqref{eq:sampleloss}, giving
\begin{equation}
    \widehat\vartheta_{M,\rho}
    =
    (\widehat\eta_{M,\rho},\widehat B_{M,\rho})
    \in
    \argmin_{(\eta,B)\in\Theta_M}
    \bigg\{
        L_{n,M}(\eta,B)
        +\rho\sum_{j<k}\|B_{jk}\|_{\F}
    \bigg\},
    \qquad \rho\geq0.
    \label{eq:estimator}
\end{equation}

The penalty can set all $M^2$ entries of a block to zero together. Within a selected block, interactions may involve several frequencies and connect distinct frequencies. 
Since the graph structure is determined solely by the pairwise interaction terms, the node parameters $\eta_j$ are left unpenalized. This choice also avoids potential distortions in edge scores that may arise from penalizing node parameters \citep{FanFengLengWu2026}.

For fixed $M$ and $\rho$, let $\widehat\eta_j$ and $\widehat B_{jk}$ denote the fitted blocks. Inverting the scaling in \eqref{eq:truncated-truth} and expanding in the reference eigenfunctions gives
\begin{equation}\label{eq:backtransform}
 \widehat K_{jk}=\Lambda_{j,M}^{-1/2}\widehat B_{jk}\Lambda_{k,M}^{-1/2},
 \qquad
 \widehat{\mathcal K}_{jk}=\sum_{r,\ell=1}^M[\widehat K_{jk}]_{r\ell}
              (\phi_{jr}\otimes\phi_{k\ell}).
\end{equation}
Set all omitted coefficients to zero and write $\widehat{\mathcal K}_M$ for the reconstructed operators. For a reporting threshold $\tau\geq0$, the estimated edge set is
\begin{equation}
    \widehat E_{M,\tau}
    =
    \left\{
        (j,k):j<k,\ 
        \|\widehat{\mathcal K}_{jk}\|_{\HS}>\tau
    \right\}.
    \label{eq:method_graph}
\end{equation}
Positive reference eigenvalues ensure that $\widehat{\mathcal K}_{jk}=0$ if and only if $\widehat B_{jk}=0$. Thus, for an exact minimizer of \eqref{eq:estimator}, $\tau=0$ selects all nonzero fitted blocks.

The cutoff $M$ sets the resolution, $\rho$ controls shrinkage on the standardized scale and $\tau$ acts on the original operator scale. The transformation in \eqref{eq:backtransform} amplifies errors at frequencies with small reference eigenvalues.

In Section~\ref{app:solver-details} of the supplementary material, we give the consensus ADMM updates, stopping criteria and rules for choosing $M$, $\rho$ and $\tau$.

\section{Statistical theory}\label{sec:theory}

In this section, we first compare the population fit \eqref{eq:pseudotrue} with the direct truncation \eqref{eq:truncated-truth}. Finite-sample risk bounds are then derived for a fixed number of nodes. For growing graphs, the analysis covers uniform node estimation, exact graph recovery and the minimax risk for estimating the original operators.

\subsection{The projected law and its population fit}\label{subsec:theory-projection}
To compare the true marginal with \eqref{eq:working}, partition $\mathcal B_0$ into retained ($\mathrm R$) and omitted ($\mathrm O$) coordinates. The block $\mathcal B_{\mathrm{RR}}$ has matrix $B_{0,M}$, and $\mathcal B_{\mathrm{RO}}$ maps omitted to retained coordinates. Write $\mathcal I_{\mathrm O}$ for the identity on the omitted subspace. Marginalization can add quadratic terms both within and between nodes.

\begin{proposition}[The projected law]\label{prop:marginal}
Under Assumptions~\ref{ass:node} and~\ref{ass:stability}, for $M\ge r_0$ the true marginal density is
\begin{align}
 &p_0^{(M)}(z)\propto\exp\left[-\tfrac12\|z\|_2^2+
          \sum_j g_j\{z_j^{(r_0)};\eta_j^0\}+\tfrac12 z^\top(B_{0,M}+D_M)z\right],\label{eq:marginal}\\
 &D_M=\mathcal B_{\mathrm{RO}}(\mathcal I_{\mathrm O}-\mathcal B_{\mathrm{OO}})^{-1}\mathcal B_{\mathrm{OR}}\succeq0 .
 \label{eq:schur}
\end{align}
Moreover, $\|D_M\|_{\op}\le\|\mathcal B_{\mathrm{RO}}\|_{\op}^2/(1-b)$ and
$(1-a-b)I\preceq-\nabla^2\log p_0^{(M)}\preceq(1+a+b)I$.
\end{proposition}

The node potentials are constant in the Gaussian integral over omitted coordinates. Block inversion then gives \eqref{eq:schur}, as in latent Gaussian graphs \citep{Chandrasekaran2012}. For approximations to marginal scores with other observation patterns, see \citet{GivensLiuReeve2025}.

If $\mathcal B_{\mathrm{RO}}=0$, direct truncation gives the retained law. More generally, $D_M$ is block diagonal across connected components (Supplement Corollary~\ref{cor:projection-components}). Within a component, the retained law identifies the sum $B_{0,M}+D_M$. Distinct graphs can give the same sum.

For example, suppose that two retained coordinates at distinct nodes interact with one omitted coordinate at a third node. Take all node potentials and other interactions to be zero. For small nonzero $u,v$, the path with coefficients $(u,v)$ and the triangle with coefficients $(u,-v)$ and direct edge $2uv$ give the same retained quadratic term on the pair, since
\[
 \begin{pmatrix}u^2&uv\\uv&v^2\end{pmatrix}
 =
 \begin{pmatrix}0&2uv\\2uv&0\end{pmatrix}
 +\begin{pmatrix}u^2&-uv\\-uv&v^2\end{pmatrix}.
\]
The working model fixes both diagonal precision entries at one. With zero node coefficients, the population score fit gives $2uv/(2-u^2-v^2)$ for the pair in both models (Supplement Section~\ref{supp:path-triangle}).

For general node potentials, subtracting the working score at the direct truncation from the marginal score in \eqref{eq:marginal} gives
\[
 \nabla_z\log p_0^{(M)}(z)-s_{\vartheta_{0,M}}(z)=D_Mz.
\]
Write $\|A\|_{\pair}^2=\sum_{j<k}\|A_{jk}\|_{\HS}^2$, using Frobenius norms for matrix blocks. The following result bounds the displacement of both sets of coefficients in terms of
\begin{equation}
 \delta_M^2(\theta_0)=\mathbb E(\|D_M Z\|_2^2) .\label{eq:r5-delta}
\end{equation}
\begin{proposition}[Population approximation of the node and edge parameters]\label{prop:pseudodisplacement}
Under the assumptions of Proposition~\ref{prop:marginal}, fix $p$, the reference, features and domains. For every unpenalized population minimizer in \eqref{eq:pseudotrue},
\begin{equation}
 \|\eta_M^*-\eta_0\|_2\le c_{\mathrm{joint}}^{-1/2}\delta_M(\theta_0),\qquad
 \|B_M^*-B_{0,M}\|_{\pair}\le\sqrt{(1+a+b)/2}\,\delta_M(\theta_0).\label{eq:pseudo-displacement}
\end{equation}
Here $c_{\mathrm{joint}}>0$ is a lower bound for the joint score curvature in the effective parameter coordinates, uniform in $M$ and in the true parameter for the stated fixed model.
\end{proposition}

The interaction bound follows from conditional variation at the other nodes. The joint bound also uses the curvature in the effective node coordinates (Supplement Proposition~\ref{fp:prop:interactioncurv} and Lemma~\ref{fp:lem:fullcurv}).

\subsection{Risk at a fixed number of nodes}\label{sec:fixedp-theory}
For fixed $p$, the risk bounds quantify a trade-off in the choice of $M$. Increasing $M$ reduces truncation bias but magnifies sampling error through \eqref{eq:backtransform}. The next assumption quantifies eigenvalue decay by $\alpha$ and interaction smoothness by $\beta$.

\begin{assumption}[Reference spectrum and interaction smoothness]\label{ass:smoothness}
For fixed $\alpha>1/2$, $\beta>0$, and positive $c_\lambda,C_\lambda,R$, the eigenvalues and basis coefficients $k_{jk}(r,\ell)=\langle\phi_{jr},\mathcal K_{jk}\phi_{k\ell}\rangle$ satisfy, for every node and pair,
\begin{align}
 c_\lambda r^{-2\alpha}\le\lambda_{jr}\le C_\lambda r^{-2\alpha},\quad r\ge1,\label{eq:spectrum}\\
 \sum_{r,\ell\ge1}(1+r^2+\ell^2)^{\beta} k_{jk}(r,\ell)^2\le R^2.\label{eq:smoothness}
\end{align}
\end{assumption}
For the fixed reference, features, domains and bounds of Assumptions~\ref{ass:node}, \ref{ass:stability} and~\ref{ass:smoothness}, the class of full-curve laws with at most $s$ edges has parameter set
\[
 \mathcal F(p,s)=\left\{(\eta,\mathcal K)\ \middle|\
 \begin{aligned}
 &\eta_j\in\mathcal E_j\ (j\le p),\quad |E(\mathcal K)|\le s,\quad \|\mathcal B\|_{\op}\le b,\\
 &\max_{j<k}\sum_{r,\ell\ge1}(1+r^2+\ell^2)^\beta k_{jk}(r,\ell)^2\le R^2
 \end{aligned}\right\}.
\]
For $\theta_0\in\mathcal F(p,s)$, the direct truncation $\vartheta_{0,M}$ is in $\Theta_M$ for each $M\ge r_0$. To assess the population fit, let $\mathcal K_M^*$ be the reconstruction in \eqref{eq:backtransform} applied to $B_M^*$ and let $\Pi_M\mathcal K_0$ be the true collection with all omitted coefficients set to zero. Write $\omega_M=\|\mathcal K_0-\Pi_M\mathcal K_0\|_{\pair}$. Orthogonality gives
\begin{equation}
 \|\mathcal K_M^*-\mathcal K_0\|_{\pair}^2
 =\|\mathcal K_M^*-\Pi_M\mathcal K_0\|_{\pair}^2+\omega_M^2,
 \label{eq:orthogonal-risk}
\end{equation}
in which only the first term depends on the population fit. At fixed $p$, Proposition~\ref{prop:pseudodisplacement} and Assumption~\ref{ass:smoothness} yield the following bounds (Supplement Proposition~\ref{fp:prop:bias}).
\begin{equation}
 \delta_M(\theta_0)\le C_p M^{-2\alpha-2\beta},\qquad
 \|\mathcal K_M^*-\Pi_M\mathcal K_0\|_{\pair}\le C_p \omega_M^2 .
 \label{rev:eq:population-tail}
\end{equation}
Applying Supplement Lemma~\ref{fp:lem:schurtail} to \eqref{eq:schur} under \eqref{eq:spectrum} and \eqref{eq:smoothness} gives
\[
 \|D_M\|_{\HS}\le\frac{\|\mathcal B_{\mathrm{RO}}\|_{\HS}^2}{1-b}
 \le\frac{C_\lambda^2\omega_M^2}{(1-b)(M+1)^{2\alpha}},
 \qquad \omega_M^2\le sR^2\{1+(M+1)^2\}^{-\beta}.
\]
The factor $(M+1)^{-2\alpha}$ offsets the amplification of order $M^{2\alpha}$ in \eqref{eq:backtransform}. Thus, the squared population error in \eqref{eq:orthogonal-risk} is $\omega_M^2+O(\omega_M^4)$.

Two models in the same class with identical retained laws share a population minimizer. If both omitted norms are at most $t$, their direct retained operators differ by at most $2C_pt^2$. In a class allowing three edges, the path and triangle of Supplement Section~\ref{supp:path-triangle} attain this order at fixed $M$ as $t$ tends to zero.

The following theorem bounds the finite-sample risks of the group-penalized estimator for both the node coefficients and the full interaction operators.
\begin{theorem}[Fixed-$p$ node and original-operator risks]\label{fp:thm:upper}
Fix $p\ge2$, $r_0$, $q_0$ and $\mathcal F(p,s)$. The number of free coordinates is $d_M=\sum_j q_j+\binom p2 M^2$. For $M\ge r_0$, $n\ge C_0d_M$ and deterministic $0\le\rho\le M/n^{1/2}$, any measurable minimizer of \eqref{eq:estimator} satisfies, for each $\theta_0\in\mathcal F(p,s)$,
\begin{equation}
 \mathbb E_{\theta_0}(\|\widehat\eta_{M,\rho}-\eta_0\|_2^2)
 \le C\{M^2/n+\delta_M^2(\theta_0)+\rho^2+\exp(-cn)\}.\label{fp:eq:eta-risk-main}
\end{equation}
Uniformly over the class,
\begin{align}
 \sup_{\theta_0\in\mathcal F(p,s)}\mathbb E_{\theta_0}(\|\widehat\eta_{M,\rho}-\eta_0\|_2^2)
 &\le C\{M^2/n+M^{-4\alpha-4\beta}+\rho^2+\exp(-cn)\},\label{eq:r5-uniform-eta}\\
 \sup_{\theta_0\in\mathcal F(p,s)}\mathbb E_{\theta_0}(\|\widehat{\mathcal K}_M-\mathcal K_0\|_{\pair}^2)
 &\le C\{M^{4\alpha+2}/n+M^{-2\beta}+M^{4\alpha+1}\exp(-cn)\}.\label{fp:eq:upperrisk}
\end{align}
The constants $C,c,C_0$ are independent of $n,M,\theta_0$.
\end{theorem}

According to the theoretical results in Theorem~\ref{fp:thm:upper}, balancing the two leading terms in \eqref{fp:eq:upperrisk} gives $M\asymp n^{1/(2\beta+4\alpha+2)}$ and squared operator risk $O\{n^{-2\beta/(2\beta+4\alpha+2)}\}$. At this deterministic cutoff the same rate holds for an exact fit to all $n$ observations with a data-dependent penalty $0\le\widehat\rho\le A_\rho M/\sqrt n$ almost surely for fixed $A_\rho$ (Supplement Corollary~\ref{fp:cor:boundedpenalty}).

The original node coefficients can also be estimated from the core alone. At $M=r_0$, \eqref{eq:marginal} gives the density
\[
 p_{\eta_0,S_0}(u)\propto\exp\left\{\sum_j g_j(u_j;\eta_j^0)-\tfrac12 u^\top S_0 u\right\},
 \qquad S_0=I-B_{0,r_0}-D_{r_0}.
\]
Maximizing the core likelihood over the node domains and symmetric $S$ with $(1-b)I\preceq S\preceq(1+b)I$ gives an estimator $\widetilde\eta$ satisfying $\sup_{\theta_0\in\mathcal F(p,s)}\mathbb E_{\theta_0}(\|\widetilde\eta-\eta_0\|_2^2)\le C/n$ (Supplement Proposition~\ref{prop:r8-core}). The free quadratic term absorbs the entire Schur correction.

The next theorem gives a matching lower bound for estimators based on the full curves.
\begin{theorem}[Fixed-$p$ operator lower bound]\label{fp:thm:lower}
If $p\ge2$, $s\ge1$, $R>0$ and $b>0$, for all sufficiently large $n$,
\[
 \inf_{\widetilde{\mathcal K}}\sup_{\theta_0\in\mathcal F(p,s)}
 \mathbb E_{\theta_0}(\|\widetilde{\mathcal K}-\mathcal K_0\|_{\pair}^2)
 \ge c\,n^{-2\beta/(2\beta+4\alpha+2)} .
\]
\end{theorem}

Combining Theorems~\ref{fp:thm:upper} and~\ref{fp:thm:lower}, we conclude that the proposed estimator attains the full-curve minimax rate using only $M\asymp n^{1/(2\beta+4\alpha+2)}$ scores per curve. At this resolution, the truncation and sampling terms in the upper bound are of the same order. Consequently, using additional coordinates cannot improve the minimax rate.

\subsection{Uniform node estimation and graph recovery for growing \texorpdfstring{$p$}{p}}\label{sec:growingp-theory}
Now consider uniform node estimation and graph recovery when $p=p_n$ grows with $n$. Let $\mathcal S=\{(j,k):j<k,\ B_{jk}^0\ne0\}$ denote the support of the direct truncation in \eqref{eq:truncated-truth}. Truncation can hide an edge, and $D_M$ can induce an interaction outside $\mathcal S$.

Let $\mathsf D_j(z_j)$ be the $M\times q_j$ matrix with columns $\nabla\widetilde T_{j\ell}\{z_j^{(r_0)}\}$ padded with zeros outside the core. In the effective node coordinates and one block per pair $j<k$, write
\[
 \Gamma=\nabla_\vartheta^2\mathbb E\{\ell_M(\vartheta;Z)\}
 =\begin{pmatrix}A_\eta&\mathsf C\\ \mathsf C^\top&G\end{pmatrix},
 \qquad A_\eta=\diag(A_1,\ldots,A_p),
 \qquad \mathsf H=G-\mathsf C^\top A_\eta^{-1}\mathsf C.
\]
Empty node blocks are omitted, with $\mathsf H=G$ if all are empty.

\begin{assumption}[Uniform regularity at the fitted cutoff]\label{ass:growingp}
The bounds hold uniformly in $p$.

\par\noindent\textup{(H1)}\enspace Uniformly in $j,\ell,z_j$ and $u$, $\|\mathsf D_j(z_j)\|_{\op}\le\Xi_1$ and $\|\nabla^2\widetilde T_{j\ell}(u)\|_{\op}\le\Xi_2$.
\par\noindent\textup{(H2)}\enspace The means satisfy $\max_j\|\mathbb E (Z_j)\|_2\le\mu_Z$. On every nonempty effective node block, $A_j=\mathbb E\{\mathsf D_j(Z_j)^\top\mathsf D_j(Z_j)\}\succeq c_\eta I$ for some $c_\eta>0$.
\par\noindent\textup{(H3)}\enspace If $\mathcal S\ne\varnothing$, the profiled interaction matrix satisfies
\[
 \|\mathsf H_{\mathcal{S}\mathcal{S}}^{-1}\|_{\mathrm{row}}\le C_{\mathrm{irr}},\qquad
 \|\mathsf H_{\mathcal{S}^c\mathcal{S}}\mathsf H_{\mathcal{S}\mathcal{S}}^{-1}\|_{\mathrm{row}}\le1-\gamma ,
\]
where $\|A\|_{\mathrm{row}}=\max_e\sum_f\|A_{ef}\|_{\op}$, $0<C_{\mathrm{irr}}<\infty$ and $0<\gamma\le1$. Empty block sums and norms are zero.
\par\noindent\textup{(H4)}\enspace The true coefficients of each nonempty effective node block lie at least $r_\eta>0$ from the relative boundary of their domain, and $\|\mathcal B_0\|_{\op}\le b-r_B$ for some $r_B>0$.

\end{assumption}

Conditions (H1) and (H2) control the node derivatives and curvature. After the node coefficients are profiled out, (H3) limits the influence of active pairs on inactive pairs, and (H4) leaves room for estimation error within the constraints. Sections~\ref{supp:r5-reg}, \ref{supp:node-curvature} and~\ref{supp:quantitative-details} of the supplementary material detail the relevant scales and give sufficient conditions for the node and interaction Gram matrix bounds.

The next two corollaries give a simultaneous error bound for all node coefficients and a sufficient signal strength for exact recovery of the functional graph.

\begin{corollary}[Simultaneous nodewise consistency]\label{cor:r5-nodewise}
Let the maximum degree of the full graph be bounded by a fixed $d_0\ge 1$. Suppose that Assumptions~\ref{ass:node}, \ref{ass:stability}, \ref{ass:smoothness} and~\ref{ass:growingp} hold with common constants at $M=M_n\ge r_0$. Let $M\to\infty$, $\varepsilon_n\downarrow0$ and
\[
 a_n=\{M^2+\log(p/\varepsilon_n)\}/n\to0,\qquad
 r_n=\sqrt{a_n}+a_n+M^{-2\alpha-2\beta}.
\]
Fix $C_\rho$ sufficiently large and take $\rho=C_\rho r_n$. There is a constant $C$ depending only on $C_\rho$, $d_0$ and the common bounds such that, for all sufficiently large $n$,
\begin{equation}
 \mathbb P_{\theta_0}\!\left(\max_{j\le p}\|\widehat\eta_j-\eta_j^0\|_2\le C r_n\right)
 \ge1-\varepsilon_n .\label{eq:r5-nodewise}
\end{equation}
\end{corollary}
\par\indent
The sampling terms $\sqrt{a_n}+a_n$ in $r_n$ account for the $M^2$ coefficients per block and the search over node pairs. The term $M^{-2\alpha-2\beta}$ bounds the effect of omitted interactions.

On the same event, Supplement Proposition~\ref{sg:prop:support} controls the error in every interaction block. This yields the following graph recovery criterion.

\begin{corollary}[Recovery of the functional graph]\label{cor:r5-graph}
Under the conditions of Corollary~\ref{cor:r5-nodewise}, with probability at least $1-\varepsilon_n$, the node error bound in \eqref{eq:r5-nodewise} holds jointly with
\[
 \operatorname{supp}(\widehat B_{M,\rho})\subseteq\mathcal S\subseteq E(\mathcal K_0),\quad
 \max_{j<k}\|\widehat B_{jk}-B^0_{jk}\|_{\F}\le e_n,\quad e_n=3C_{\mathrm{irr}}\rho .
\]
On this event, for $\tau\ge0$ and a nonempty full graph, $\widehat E_{M,\tau}=E(\mathcal K_0)$ if
\begin{equation}
 \min_{(j,k)\in E(\mathcal K_0)}\|\mathcal K_{jk}^0\|_{\HS}>
 R\{1+(M+1)^2\}^{-\beta/2}+c_\lambda^{-1}M^{2\alpha} e_n+\tau .
 \label{eq:r5-signal}
\end{equation}
For an empty full graph, $\widehat E_{M,\tau}$ is empty on the event.
\end{corollary}

The above corollary identifies three components of the signal strength condition for exact graph recovery: the functional truncation error, the estimation error on the original operator scale, and the thresholding level.



\subsection{Minimax risk on sparse graphs}\label{subsec:sparse-minimax}

We now derive the minimax risk for estimating interaction operators on sparse graphs. The block error bound in Corollary~\ref{cor:r5-graph} applies even to arbitrarily weak edges. On the same event, support containment gives, for a graph with at most $s$ edges,
\[
 \|\widehat B_{M,\rho}-B_{0,M}\|_{\pair}^2
   =\sum_{(j,k)\in\mathcal S}\|\widehat B_{jk}-B_{jk}^0\|_{\F}^2\le s e_n^2 .
\]
The transformation in \eqref{eq:backtransform} and orthogonality of the retained and omitted coefficients yield
\[
 \|\widehat{\mathcal K}_M-\mathcal K_0\|_{\pair}^2
 \le c_\lambda^{-2} M^{4\alpha}s e_n^2+\omega_M^2 .
\]
This bound separates the cost of estimating the retained interactions from the error due to truncation.

Write $d(\mathcal K)=\max_j|\{k\ne j:\mathcal K_{jk}\ne0\}|$. With common constants in (H1) to (H4), define
\[
 \begin{aligned}
 &\mathcal F(p,s;M)=\{\theta\in\mathcal F(p,s): d(\mathcal K)\le d_0,\
               \text{(H1) to (H4) hold at }M\},\\
 &\mathcal F_{\mathrm{unif}}(p,s)=\bigcap_{M=r_0}^{\infty}\mathcal F(p,s;M).
 \end{aligned}
\]
The intersection runs over integer cutoffs. Take $d_0\ge1$, $C_{\mathrm{irr}}\ge1/2$ and $0<r_B<b$. Assume that the dictionaries satisfy (H1), each $\mathcal E_j$ contains the relative ball of radius $r_\eta$ about zero and the standard Gaussian core satisfies the Gram bound in (H2) on every nonempty node block.
The upper bound holds on $\mathcal F(p,s;M_n)$ at the fitted cutoff (Supplement Lemma~\ref{lem:expected-risk}). Both lower bound constructions belong to $\mathcal F_{\mathrm{unif}}(p,s)$ (Supplement Proposition~\ref{prop:uniform-packing}).

The following theorem gives the minimax rate on this class and a cutoff attaining it.
\begin{theorem}[Sparse operator minimax rate]\label{sg:thm:minimax}
Let $p\ge4$, $1\le s\le\lfloor p/4\rfloor$, $\log p=o(n)$ and fix the above constants, references and dictionaries as in the class definition. For all sufficiently large $n$,
\begin{equation}
 \inf_{\widetilde{\mathcal K}}\sup_{\theta_0\in\mathcal F_{\mathrm{unif}}(p,s)}
 \mathbb E_{\theta_0}(\|\widetilde{\mathcal K}-\mathcal K_0\|_{\pair}^2)
 \asymp s\max\{n^{-2\beta/(2\beta+4\alpha+2)},(\log p/n)^{2\beta/(2\beta+4\alpha)}\}.\label{eq:r5-sparse-minimax}
\end{equation}
With the deterministic penalty of Corollary~\ref{cor:r5-nodewise} at $\varepsilon_n=(np)^{-4}$, the estimator in \eqref{eq:estimator} attains the upper bound at
\[
 M=\max\Bigl[r_0,\lfloor\min\{n^{1/(2\beta+4\alpha+2)},(n/\log p)^{1/(2\beta+4\alpha)}\}\rfloor\Bigr].
\]
\end{theorem}

The minimax rate in Theorem~\ref{sg:thm:minimax} reflects two distinct sources of statistical complexity: estimating the interaction operators on known active pairs and locating the active pairs. For one active edge at a given location, there are $M^2$ standardized coefficients. The largest squared reconstruction factor is of order $M^{4\alpha}$, and truncation costs order $M^{-2\beta}$ in squared loss. When the active pairs are unknown, uniform control over candidate blocks introduces $\log p$ in the stochastic term. The two balances are
\[
 M^{-2\beta}\asymp M^{4\alpha+2}/n,\qquad
 M^{-2\beta}\asymp M^{4\alpha}(\log p)/n .
\]
Sparse additive regression has separate costs for estimating component functions and locating the active variables \citep{RaskuttiWainwrightYu2012}. Here inverse scaling enters both balances, which cross at $\log p\asymp n^{2/(2\beta+4\alpha+2)}$.

\section{Simulation studies}\label{sec:simulation-design}
The simulations examine how projection changes the graph, how density scores relate to operator error and how accurately seven methods rank and select edges.

In each replication, $n$ independent vectors of standardized scores were drawn from $p_m$. The first $M$ of the $m$ coordinates per curve were retained for fitting, with basis coefficients $x_{jr}$ given by
\[
 p_m(z)\propto\exp\bigg\{-\tfrac12 z^\top(I_{pm}-B)z+\sum_{j=1}^p g_j(z_j)\bigg\},
 \qquad x_{jr}=\lambda_{jr}^{1/2}z_{jr}.
\]
Here $B_{kj}=B_{jk}^\top$ and unspecified blocks vanish. For $g_j=0$ the scores are Gaussian with precision $I_{pm}-B$. Cosine tilts were sampled by rejection from this Gaussian law. Coordinates beyond $m$ are independent of those simulated. Operator error is the squared Hilbert--Schmidt loss $\|\widehat{\mathcal K}_M-\mathcal K_0\|_{\pair}^2$ with estimates padded by zeros.

\subsection{How projection changes the graph}\label{subsec:projection-edges}
Two Gaussian designs illustrate how omitting a coordinate can induce an apparent edge or conceal a genuine one.

\runinheading{\textit{Induced edge.}}
In a three-node Gaussian path, nodes 1 and 2 were linked only through node 3. With $m=3$ and $\lambda_r=r^{-2}$, the only nonzero operator coefficients for $j<k$ were $k_{j3}(1,3)=3u$ for $j=1,2$. Moving both to $(3,3)$ in the control preserved their norms but changed their standardized values from $u$ to $u/3$. For $u\in\{0,0.05,0.10,0.15,0.20,0.30,0.40\}$, the same standard normal draws were used across designs and strengths within each of 400 replications of size 2000. Unpenalized score matching (SM) was applied at $M=2$ and $3$.

At $M=2$ the shared omitted coordinate induces an endpoint interaction $u^2$ by \eqref{eq:schur}. Fixing the diagonal blocks in the working model gives the population fit $u^2/(1-u^2)$. At $u=0.40$ the fitted mean was $0.18963$ (Monte Carlo standard error $0.00100$), close to the population value $0.19048$. The population fit is zero in the control and at $M=3$ in both designs (Supplement Section~\ref{supp:paired-projection}, Fig.~\ref{fig:projection-control} and Table~\ref{tab:paired-projection}).

\runinheading{\textit{Hidden edges.}}
Four independent three-node Gaussian chains had reference standard deviations $(1,1/2,1/4)$. The two successive standardized blocks on each chain were $0.12\diag(1,1,0)$ and $0.12\diag(0,0,1)$. The third coordinates are independent of the first two, so $D_2=0$. Only four of the eight edges remain visible at $M=2$. SM was fitted at $M=2$ and $3$ on ten samples of size 1000 with common validation folds. Average precision (AP) measures edge ranking accuracy.

\begin{figure}[!htbp]
\centering
\includegraphics[width=\linewidth]{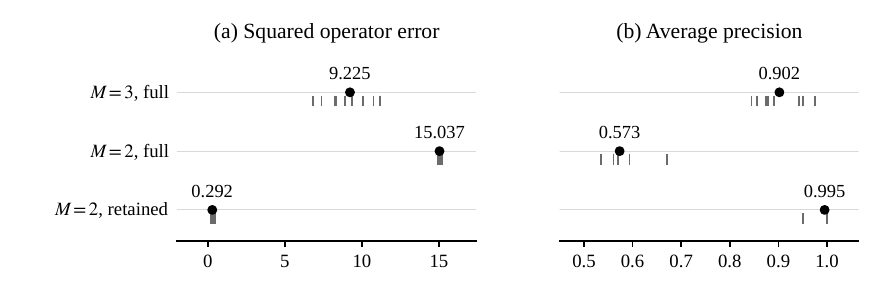}
\caption{Fitted resolution and evaluation target. Dots show means and ticks individual values for ten samples of size 1000. The first two rows use the full eight-edge target, padding the two-component estimate with zeros. The last two rows evaluate the same fit against different targets.}
\label{fig:s5-targets}
\sFiveAlt{The two-component fit ranks the retained edges almost perfectly. Against the full graph it has lower average precision and greater operator error than the three-component fit.}
\end{figure}

For the same two-coordinate fit, mean AP fell from $0.995$ against the retained graph to $0.573$ against the full graph (Fig.~\ref{fig:s5-targets}). Including the third coordinate raised full-graph AP to $0.902$ and reduced operator error in all ten samples. The four hidden edges could be deleted without changing the two-coordinate law, so increasing $n$ at $M=2$ cannot resolve this ambiguity.

\subsection{Density scores and original-scale operator error}\label{subsec:density-operator}
The next experiment tested whether a better density score also indicated more accurate interaction estimates. On ten nodes, only $(1,2)$ and $(3,4)$ interacted, with $k_{jk}(r,\ell)=0.2r^{-2}\mathbb I\{r=\ell\}$ and $\lambda_r=r^{-2}$. Scores at the first two frequencies were drawn from their exact marginal law ($m=M=2$, $D_2=0$). Each node had potential $\eta\cos(z_{j1})$, with $\eta=0$ or $0.1$. SM estimated each node coefficient in both families.

Each of 30 independent replications per family used nested training samples of sizes 100, 300 and 1000 and an independent test sample of size 1000. Table~\ref{tab:fixed-reference-K} reports operator errors for four methods and paired differences in test Hyv\"arinen score between SM and the functional graphical lasso of \citet{QiaoGuoJames2019} (Qiao).

\begin{table}[!htbp]
\centering\small\setlength{\tabcolsep}{1.6pt}
\caption{Mean squared operator errors and mean paired difference in held-out Hyv\"arinen score, with Monte Carlo standard errors in parentheses}\label{tab:fixed-reference-K}
\begin{tabular*}{\linewidth}{@{\extracolsep{\fill}}lrccccc@{}}
Nodes & $n$ & SM & Qiao & WMP & PS & Score difference\\
\multicolumn{7}{@{}l}{Gaussian}\\
 & 100 & $0.0866\,(0.0006)$ & $0.1037\,(0.0098)$ & $0.1278\,(0.0160)$ & $0.0870\,(0.0035)$ & $-0.299\,(0.024)$ \\
 & 300 & $0.0758\,(0.0020)$ & $0.0387\,(0.0018)$ & $0.0788\,(0.0060)$ & $0.0705\,(0.0051)$ & $-0.034\,(0.006)$ \\
 & 1000 & $0.0415\,(0.0024)$ & $0.0307\,(0.0012)$ & $0.0428\,(0.0032)$ & $0.0332\,(0.0032)$ & $-0.014\,(0.003)$ \\
\multicolumn{7}{@{}l}{Cosine}\\
 & 100 & $0.0866\,(0.0010)$ & $0.1204\,(0.0097)$ & $0.1369\,(0.0205)$ & $0.0857\,(0.0033)$ & $-0.342\,(0.023)$ \\
 & 300 & $0.0783\,(0.0018)$ & $0.0458\,(0.0031)$ & $0.0968\,(0.0137)$ & $0.0807\,(0.0072)$ & $-0.055\,(0.006)$ \\
 & 1000 & $0.0477\,(0.0019)$ & $0.0346\,(0.0013)$ & $0.0509\,(0.0040)$ & $0.0334\,(0.0025)$ & $-0.017\,(0.003)$ \\
\end{tabular*}
\par\smallskip\begin{minipage}{\linewidth}\footnotesize
The score difference is SM minus Qiao. Lower values are better for both criteria. The prespecified penalties for SM and Qiao were $4M/\sqrt n$ and $0.5\gamma_{\max}$, respectively, where $\gamma_{\max}$ is the largest Frobenius norm of an off-diagonal sample covariance block. The operator graphical lasso \citep[WMP,][]{WaghmareMasakPanaretos2025} and partial separability \citep[PS,][]{ZapataOhPetersen2022} used the known basis and common two-fold validation by Hyv\"arinen score. For cosine nodes, Gaussian fits are evaluated as working-model reconstructions of the generating operator (Supplement Section~\ref{supp:simulation-details}).
\end{minipage}
\end{table}

SM had a lower mean held-out Hyv\"arinen score than Qiao throughout Table~\ref{tab:fixed-reference-K}. Its operator error, however, was close to that of the zero estimator at the smallest sample size and exceeded Qiao's at both larger sizes in each family.

The density score depends on the node potentials as well as the interactions. Operator loss weights each squared error in a standardized interaction coefficient by $1/(\lambda_r\lambda_\ell)$, a factor of 16 at $r=\ell=2$. Both methods incur the same omitted loss $2(0.2)^2\sum_{r>2}r^{-4}$. A post hoc decomposition at $n=1000$ for Gaussian nodes showed similar errors for the two mean estimates but greater sampling variability for SM (Supplement Section~\ref{supp:simulation-details}).

\subsection{Edge ranking and selection}\label{sec:formal-simulation}
The final comparison examined edge ranking and selection when all interacting coordinates were observed. Four independent chains of three nodes each gave eight edges among 66 pairs. With $m=M=2$, let $D=\diag(1,1/2)$ contain the reference standard deviations and let $R(\pi/4)$ rotate anticlockwise by $45^\circ$. The two successive standardized blocks on each chain were $0.12D$ and $0.12D R(\pi/4)$. The second block couples different frequencies, a feature excluded by partial separability in the reference basis. These blocks were held fixed while the node potential varied according to
\[
  g_j(z_j)=c\sum_{r=1}^2 \tfrac{40}{9}\cos(3z_{jr}/4+\pi/4),
  \qquad c\in\{0,0.18\}.
\]
Gaussian draws were generated separately for each chain, with rejection sampling for $c=0.18$. At $n=1000$, all seven methods used the same 50 Gaussian and 130 cosine datasets and the same three validation folds, with method-specific losses and penalty grids.

Pseudo-likelihood (PL) shared the model, constraints and group penalty with SM. The other methods were Qiao, PS, a scalar-coordinate fit \citep[SE,][]{YangNingLiu2018}, a normal-scores copula fit \citep[NS-L,][]{SoleaLi2022} and an additive functional graphical model \citep[AFGM,][]{SoleaDette2022}. Rankings were assessed by AP and the area under the receiver operating characteristic curve (AUC). True and false selections, $F_1$ and exact recovery were evaluated after thresholding.

\begin{table}[!htbp]
\centering\small\setlength{\tabcolsep}{1.3pt}
\caption{Mean ranking scores and squared original-scale operator error at $n=1000$, with Monte Carlo standard errors in parentheses}\label{tab:formal-comparison}
\begin{tabular*}{\linewidth}{@{\extracolsep{\fill}}lcccccc@{}}
 &\multicolumn{3}{c}{Gaussian nodes}&\multicolumn{3}{c}{Cosine nodes}\\
Method & AP & AUC & Error & AP & AUC & Error\\
SM & $0.953\,(0.010)$ & $0.981\,(0.005)$ & $0.252\,(0.009)$ & $0.809\,(0.013)$ & $0.923\,(0.008)$ & $0.368\,(0.007)$ \\
PL & $0.960\,(0.008)$ & $0.985\,(0.004)$ & $0.249\,(0.008)$ & $0.803\,(0.013)$ & $0.919\,(0.007)$ & $0.371\,(0.007)$ \\
Qiao & $0.962\,(0.007)$ & $0.991\,(0.002)$ & $0.374\,(0.005)$ & $0.786\,(0.015)$ & $0.909\,(0.009)$ & W \\
PS & $0.903\,(0.009)$ & $0.965\,(0.005)$ & W & $0.679\,(0.018)$ & $0.851\,(0.011)$ & W \\
SE & $0.881\,(0.016)$ & $0.945\,(0.009)$ & $0.461\,(0.008)$ & $0.410\,(0.028)$ & $0.680\,(0.018)$ & $0.568\,(0.008)$ \\
NS-L & $0.942\,(0.011)$ & $0.974\,(0.006)$ & n/a & $0.714\,(0.022)$ & $0.871\,(0.014)$ & n/a \\
AFGM & $0.579\,(0.028)$ & $0.811\,(0.018)$ & n/a & $0.310\,(0.016)$ & $0.639\,(0.011)$ & n/a \\
\end{tabular*}
\par\smallskip\begin{minipage}{\linewidth}\footnotesize
AP and AUC use all 66 pairs on 50 Gaussian and 130 cosine datasets (129 cosine fits for SE). For SM and PL, standardized block norms at or below $2^{-25}$ were set to zero and the remaining pairs selected. This cutoff differs from the original-scale threshold in \eqref{eq:method_graph}. Errors use unrounded estimates. W denotes a working-model reconstruction (Supplement Table~\ref{tab:r12-core-graph}) and n/a indicates no comparable estimate.
\end{minipage}
\end{table}

For Gaussian nodes, Qiao had the highest mean AP, the primary ranking criterion. SM and PL had slightly lower AP and smaller operator errors (Table~\ref{tab:formal-comparison}). Mean AP fell for every method under the cosine tilt. SM then had the highest mean AP, but its lead over PL was small relative to its uncertainty (paired difference $0.00654$, Monte Carlo standard error $0.00506$).

\begin{figure}[!htbp]
\centering
\includegraphics[width=.96\linewidth]{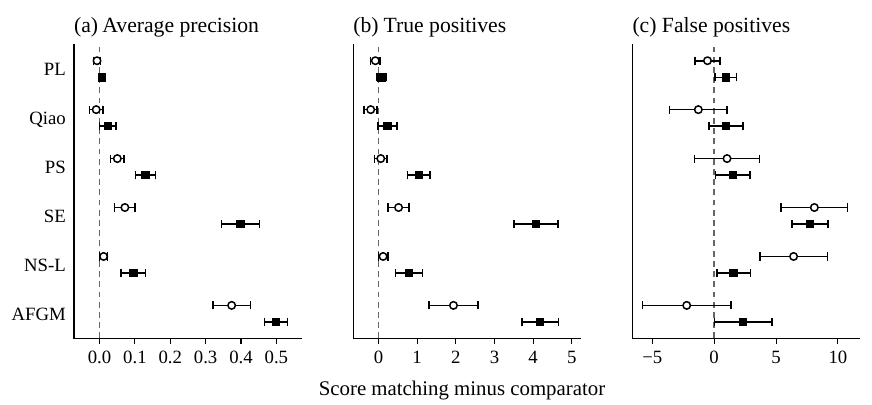}
\caption{Mean paired differences at $n=1000$ (SM minus comparator) for Gaussian (circles) and cosine (squares) nodes. Bars extend 1.96 Monte Carlo standard errors either way. Positive values denote higher AP (a), more true positives (b) or more false positives (c).}
\label{fig:s5-paired}
\sFiveAlt{Under the cosine tilt, SM and PL recover similar numbers of true edges. SM selects more false edges.}
\end{figure}

For cosine nodes, SM selected slightly more true edges than PL on average ($7.12$ versus $7.05$) and more false edges ($10.69$ versus $9.75$) (Fig.~\ref{fig:s5-paired}). Its mean $F_1$ was lower ($0.586$ versus $0.607$). Each method recovered the graph exactly once in 130 samples (Supplement Tables~\ref{tab:r12-core-graph} and~\ref{tab:s5-extra-selection}).

SM and PL were also compared on 50 paired cosine datasets at each of $n=500$ and $2000$. Mean AP rose with sample size for both methods. At all three sizes the AP difference was within two paired Monte Carlo standard errors of zero. At $n=1000$, retaining tiny positive scores widened the gap (Supplement Fig.~\ref{fig:s5-roc-pr} and Tables~\ref{tab:s5-extra-sizes} and~\ref{tab:rounding}).

The eight-edge design at fixed $M$ lies outside the sparsity range of Theorem~\ref{sg:thm:minimax}. Supplement Sections~\ref{sec:simulation-additional-panels} and~\ref{supp:formal-outcomes} cover weak signals and tuning, respectively.

\FloatBarrier

\section{Conditional prediction in two EEG studies}\label{sec:eeg-analysis}
In this section, we apply the proposed method to two EEG datasets and evaluate its performance in conditional density estimation and prediction. Conditional log loss and squared error are used to assess predictive densities and conditional means, respectively, in held-out participants. A common ridge regression framework is further employed to compare the predictive performance of the neighbourhoods selected by different methods.

\subsection{Conditional density in the UCI cohort}\label{sec:uci-eeg}
The UCI analysis assessed prediction within clinical groups. Single-stimulus trials were averaged at 61 electrodes for 75 participants with alcohol dependence and 43 controls \citep{BegleiterEEG1995}. Five stratified outer folds held out participants, with three inner folds for tuning. Mean curves, a common temporal basis and electrode-specific scales were estimated within each training partition (Supplement Fig.~\ref{fig:eeg-representation}). Separate graphs were fitted by group using two scores per electrode. Earlier fits used 24 participants and the other 94 had also been examined, making this analysis exploratory (Supplement Section~\ref{supp:r5-eeg-model}).

Adding linear and within-electrode quadratic terms to the model in Section~\ref{sec:estimation} gives, up to a constant, the log density
\begin{equation}
 a^\top z-\tfrac12 z^\top Qz+\sum_r\eta_r\phi(z_r),\qquad
 \phi(t)=\tfrac{40}{9}\cos(3t/4+\pi/4).\label{eq:r5-eeg-model}
\end{equation}
Off-diagonal electrode blocks of $Q$ encode edges. The constraints were $Q-2.5\operatorname{diag}(|\eta|)\succeq0.1I$, $Q\preceq100I$ and $|\eta_r|\leq0.2$, with $\eta=0$ for Gaussian SM. The curvature constraint was nearly binding in most cosine SM refits.

The post hoc $\alpha$-band analysis re-estimated the basis and scales on the same splits. Qiao had the lowest mean loss on both criteria in both representations (Table~\ref{tab:uci-density-band}).

\begin{table}[!htbp]
\centering
\caption[UCI conditional prediction in two representations]{Mean test losses for 118 equally weighted UCI participants. Log loss is in nats per electrode and squared error is averaged over 122 standardized coordinates. Non-Gaussian SM uses the cosine tilt. The $\alpha$ band spans 8 to 12.5~Hz}
\label{tab:uci-density-band}
\small
\setlength{\tabcolsep}{4pt}
\begin{tabular}{@{}llrrr@{}}
Representation & Loss & Qiao et al. & Gaussian SM & Non-Gaussian SM \\
Original & Conditional log loss & 1.14170 & 1.57490 & 1.58460 \\
 & Conditional mean squared error & 0.19849 & 0.38774 & 0.38753 \\
$\alpha$ band & Conditional log loss & 0.22247 & 0.79681 & 0.80152 \\
 & Conditional mean squared error & 0.08513 & 0.28745 & 0.29049 \\
\end{tabular}
\end{table}

\begin{figure}[!htbp]
\centering
\includegraphics[width=.88\linewidth]{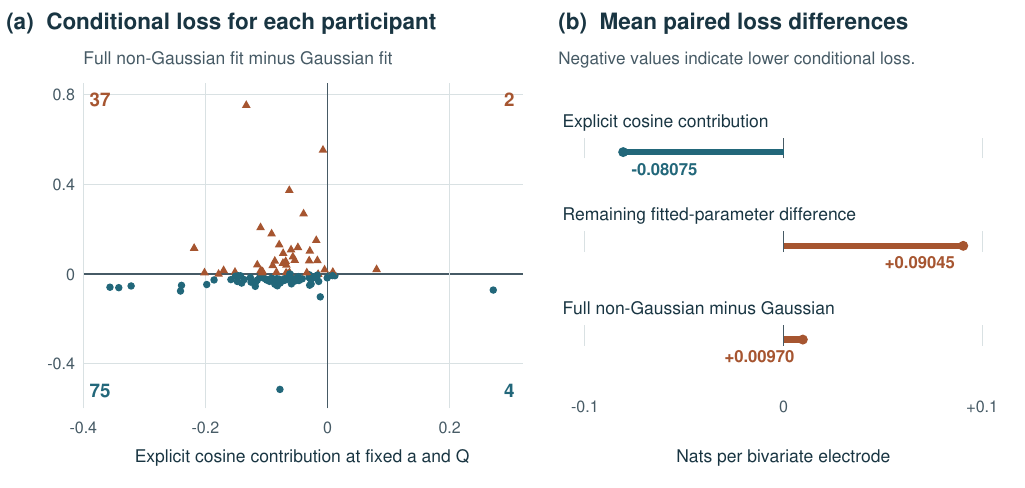}
\caption[Paired conditional density scores in the UCI cohort]{UCI conditional log loss in nats per electrode. (a) For each participant, cosine SM is compared with its zero-tilt version at fixed $(a,Q)$ (horizontal) and with Gaussian SM (vertical). Negative differences favour cosine SM. (b) Decomposition of the mean difference.}
\label{fig:uci-density-decomp}
\sFiveAlt{Restoring the cosine term lowers loss for most participants. The two mean changes nearly cancel.}
\end{figure}

On the original curves, cosine SM reduced conditional log loss relative to Gaussian SM for 79 of 118 participants. Larger losses for the others outweighed these gains. To isolate the fitted cosine term, the density was renormalized at $\eta=0$ with $(a,Q)$ held fixed. Restoring the term lowered mean loss by $0.08075$ nats per electrode, slightly less than the $0.09045$ increase from changing $(a,Q)$ at zero tilt (Fig.~\ref{fig:uci-density-decomp}).

\subsection{Prediction from graph neighbours}
A common ridge regression was fitted for each electrode using the neighbours selected by each method. Qiao selected denser graphs. In controls both SM fits returned empty graphs in two of five folds.

\begin{figure}[!htbp]
\centering
\includegraphics[width=.94\linewidth]{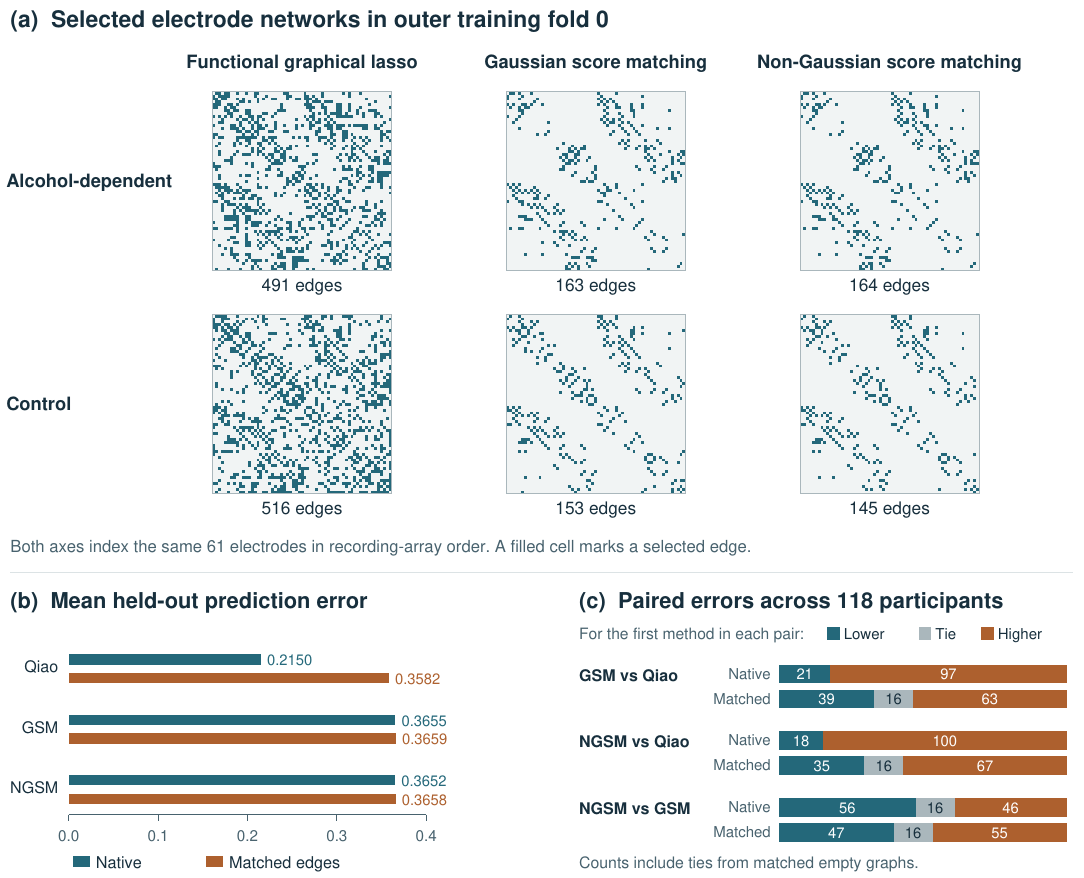}
\caption[Electrode graphs and held-out prediction in 118 participants]{UCI graphs and ridge prediction. (a) Adjacency matrices for outer training fold~0. (b) Mean squared error over 118 participants. (c) Paired counts for the first method relative to the second. Matching equalizes edge counts within group and fold. Empty matched graphs give 16 ties. GSM and NGSM denote Gaussian and cosine SM.}
\label{fig:uci-graph-prediction-118}
\sFiveAlt{Qiao has the lowest mean prediction error with the original graphs. After matching, its error rises close to those of the two SM fits, which barely change.}
\end{figure}

To match graph sizes, each method retained its strongest pairs up to the smallest edge count within each group and fold. This raised Qiao's mean squared error on the original curves from $0.215$ to $0.358$, leaving it just below the two SM errors, which remained near $0.366$ (Fig.~\ref{fig:uci-graph-prediction-118} and Supplement Table~\ref{tab:uci-ridge-118}).

\subsection{Independent test participants in PhysioNet}\label{sec:physionet-motor-imagery}
Conditional prediction was assessed independently on PhysioNet motor-imagery recordings acquired with BCI2000 \citep{SchalkEtAl2004,SchalkEEG2009,PollardEtAl2026}. Each participant contributed three left-fist imagery trials, with two scores at each of nine central electrodes from 0.5 to 2.5 seconds after the cue. Training and tuning used 82 participants. For the 24 test participants, losses were averaged first over trials and electrodes, then over participants.

Cosine SM reduced conditional log loss relative to Gaussian SM for 20 of 24 participants, by $0.05696$ nats per electrode on average over all 24. Its conditional mean had slightly higher squared error. Qiao had the lowest mean loss on both criteria. Ridge prediction errors were similar across graphs (Supplement Table~\ref{tab:fegm-motor-imagery-prediction}).

\section{Discussion}\label{sec-conc}
In this work, we develop a functional exponential-family graphical model that allows for non-Gaussian curves and estimate its pairwise interaction operators by group-penalized score matching. When the core coordinates are retained, the exact marginal law shows how a shared omitted coordinate can induce an edge between nodes that are nonadjacent in the full graph. For a fixed number of nodes, the population fit differs from the direct truncation by $O(t^2)$ on the original operator scale, where $t$ is the norm of the omitted interactions. Our estimator attains the minimax rate under squared Hilbert--Schmidt loss on the stated model classes. When the number of nodes grows, this rate reflects both the cost of reconstructing an operator on a known pair and the cost of locating the active pairs. In both EEG studies, the functional graphical lasso gave the lowest mean conditional log loss. Within score matching, the cosine model improved this loss for most participants in both studies and on average only in the motor-imagery study.

Several directions for future research are of particular interest. The present theory assumes known reference covariance operators $\mathcal C_j$. Since interactions can alter the marginal covariance of $X_j$, estimating $\mathcal C_j$ requires separating the reference variation from the effects of neighbouring curves. A first step is to establish joint identifiability of the reference and interaction operators when the eigenfunctions are known but the eigenvalues are unknown. The problem can then be extended to a shared unknown eigenbasis and to eigenspaces that vary across nodes. In each setting, a further goal is to quantify how errors in the estimated eigensystems affect graph recovery and the attainable rate for estimating $\mathcal K_{jk}$ on the original scale.

\section*{Declaration of the use of generative AI and AI-assisted technologies}
During the preparation of this work, the authors used Claude and ChatGPT
for language polishing, textual error checking, cross-check mathematical arguments and numerical results. After using these AI services, all the authors reviewed and edited the generated content as necessary, and take full responsibility for the content of this publication.

\section*{Acknowledgement}
This work was partially supported by the National Natural Science Foundation of China (12401390, 12371272, 12531013). Code for the simulation studies and EEG analyses is available at \url{https://github.com/EdwardS197c6/Score_Matching_FEGM}.

\section*{Supplementary material}
The Supplementary Material contains proofs of all the main results, additional theoretical results and their proofs, algorithmic details, simulation designs and additional numerical results, and implementation details of the EEG analyses.



\bookmark[level=1,open=true,dest=\getrefbykeydefault{fig:s5-targets}{anchor}{Doc-Start}]{Figures}
\bookmark[level=2,dest=\getrefbykeydefault{fig:s5-targets}{anchor}{Doc-Start}]{Figure 1. Full and retained targets}
\bookmark[level=2,dest=\getrefbykeydefault{fig:s5-paired}{anchor}{Doc-Start}]{Figure 2. Paired comparisons of six alternatives}
\bookmark[level=2,dest=\getrefbykeydefault{fig:uci-density-decomp}{anchor}{Doc-Start}]{Figure 3. Conditional density in UCI}
\bookmark[level=2,dest=\getrefbykeydefault{fig:uci-graph-prediction-118}{anchor}{Doc-Start}]{Figure 4. Graphs and held-out electrode prediction}
\phantomsection\label{r5:last-main}
\end{document}